\PassOptionsToPackage{unicode}{hyperref}
\PassOptionsToPackage{hyphens}{url}
\PassOptionsToPackage{dvipsnames,svgnames,x11names}{xcolor}
\documentclass[
  12pt]{article}

\usepackage{amsmath,amssymb}
\usepackage{iftex}
\ifPDFTeX
  \usepackage[T1]{fontenc}
  \usepackage[utf8]{inputenc}
  \usepackage{textcomp} 
\else 
  \usepackage{unicode-math}
  \defaultfontfeatures{Scale=MatchLowercase}
  \defaultfontfeatures[\rmfamily]{Ligatures=TeX,Scale=1}
\fi
\usepackage{lmodern}
\ifPDFTeX\else  
\fi
\IfFileExists{upquote.sty}{\usepackage{upquote}}{}
\IfFileExists{microtype.sty}{
  \usepackage[]{microtype}
  \UseMicrotypeSet[protrusion]{basicmath} 
}{}
\makeatletter
\@ifundefined{KOMAClassName}{
  \IfFileExists{parskip.sty}{%
    \usepackage{parskip}
  }{
    \setlength{\parindent}{0pt}
    \setlength{\parskip}{6pt plus 2pt minus 1pt}}
}{
  \KOMAoptions{parskip=half}}
\makeatother
\usepackage{xcolor}
\makeatletter
\ifx\paragraph\undefined\else
  \let\oldparagraph\paragraph
  \renewcommand{\paragraph}{
    \@ifstar
      \xxxParagraphStar
      \xxxParagraphNoStar
  }
  \newcommand{\xxxParagraphStar}[1]{\oldparagraph*{#1}\mbox{}}
  \newcommand{\xxxParagraphNoStar}[1]{\oldparagraph{#1}\mbox{}}
\fi
\ifx\subparagraph\undefined\else
  \let\oldsubparagraph\subparagraph
  \renewcommand{\subparagraph}{
    \@ifstar
      \xxxSubParagraphStar
      \xxxSubParagraphNoStar
  }
  \newcommand{\xxxSubParagraphStar}[1]{\oldsubparagraph*{#1}\mbox{}}
  \newcommand{\xxxSubParagraphNoStar}[1]{\oldsubparagraph{#1}\mbox{}}
\fi
\makeatother

\usepackage{longtable,booktabs,array}
\usepackage{calc} 
\usepackage{etoolbox}
\makeatletter
\patchcmd\longtable{\par}{\if@noskipsec\mbox{}\fi\par}{}{}
\makeatother
\IfFileExists{footnotehyper.sty}{\usepackage{footnotehyper}}{\usepackage{footnote}}
\makesavenoteenv{longtable}
\usepackage{graphicx}
\makeatletter
\def\maxwidth{\ifdim\Gin@nat@width>\linewidth\linewidth\else\Gin@nat@width\fi}
\def\maxheight{\ifdim\Gin@nat@height>\textheight\textheight\else\Gin@nat@height\fi}
\makeatother
\setkeys{Gin}{width=\maxwidth,height=\maxheight,keepaspectratio}
\makeatletter
\def\fps@figure{htbp}
\makeatother

\makeatletter
\@ifpackageloaded{caption}{}{\usepackage{caption}}
\AtBeginDocument{%
\ifdefined\contentsname
  \renewcommand*\contentsname{Table of contents}
\else
  \newcommand\contentsname{Table of contents}
\fi
\ifdefined\listfigurename
  \renewcommand*\listfigurename{List of Figures}
\else
  \newcommand\listfigurename{List of Figures}
\fi
\ifdefined\listtablename
  \renewcommand*\listtablename{List of Tables}
\else
  \newcommand\listtablename{List of Tables}
\fi
\ifdefined\figurename
  \renewcommand*\figurename{Figure}
\else
  \newcommand\figurename{Figure}
\fi
\ifdefined\tablename
  \renewcommand*\tablename{Table}
\else
  \newcommand\tablename{Table}
\fi
}
\@ifpackageloaded{float}{}{\usepackage{float}}
\floatstyle{ruled}
\@ifundefined{c@chapter}{\newfloat{codelisting}{h}{lop}}{\newfloat{codelisting}{h}{lop}[chapter]}
\floatname{codelisting}{Listing}

\makeatother
\makeatletter
\@ifpackageloaded{caption}{}{\usepackage{caption}}
\@ifpackageloaded{subcaption}{}{\usepackage{subcaption}}
\makeatother

\ifLuaTeX
  \usepackage{selnolig}  
\fi
\usepackage[]{natbib}
\usepackage{bookmark}

\IfFileExists{xurl.sty}{\usepackage{xurl}}{} 
\hypersetup{
  pdftitle={Title},
  pdfauthor={Author 1; Author 2},
  pdfkeywords={3 to 6 keywords, that do not appear in the title},
  colorlinks=true,
  linkcolor={blue},
  filecolor={Maroon},
  citecolor={Blue},
  urlcolor={Blue},
  pdfcreator={LaTeX via pandoc}}

\newcommand{\I}{\mathbf{I}}               
\newcommand{\X}{\mathbf{X}}               
               
\newcommand{\A}{\mathbf{A}}

\newcommand{\V}{\mathbf{V}}

\newcommand{\cov}{\text{Cov}}

\DeclareMathOperator*{\argmin}{arg\,min}
\newcommand{\tr}{\text{tr}}
\newcommand{\bbf}{\mb f}    
\newcommand{\bOmega}{\mathbf{\Omega}}    
\newtheorem{assumption}{Assumption}
\newtheorem{theorem}{Theorem}

\usepackage{multirow} 

\def\mb#1{\setbox0=\hbox{$#1$}
  \kern-.025em\copy0\kern-\wd0
  \kern.05em\copy0\kern-\wd0
  \kern-.025em\raise.0em\box0}
  
\newcommand{\anon}{1}

\begin{document}

\def\spacingset#1{\renewcommand{\baselinestretch}%
{#1}\small\normalsize} \spacingset{1}


\if1\anon
{
  \title{\bf Conditional Gaussian Graphical Models for Replicated Multivariate Time Series}
  \author{Zeda Li and Qi Xia\thanks{
    The authors gratefully acknowledge \textit{the funding from the National Science Foundation under Grant Number DMS-2418850}}\hspace{.2cm}\\
Paul H. Chook Department of Information System and Statistics,  \\ Baruch College, The City University of New York}
  \maketitle
} \fi

\if0\anon
{
  \bigskip
  \bigskip
  \bigskip
  \begin{center}
    {\LARGE\bf Title}
\end{center}
  \medskip
} \fi

\bigskip
\begin{abstract}

Understanding how conditional dependence structures in multivariate time series vary with covariates is essential in many scientific fields, including neuroscience, public health, and economics. Existing frequency-domain approaches based on the spectral precision (inverse spectral) matrix are effective for graphical modeling but are typically limited to a {\it single multivariate time series} and cannot accommodate subject-level heterogeneity. We introduce a frequency-domain conditional graphical model for {\it replicated multivariate time series} that allows estimation of covariate-dependent conditional networks. The proposed method facilitates not only the estimation of covariate-dependent spectral precision matrices but also inference on summary measures such as frequency-band-specific connectivity. Model estimates are obtained by jointly smoothing spectral matrices across both frequencies and covariates, efficiently borrowing information across neighboring subjects.  We establish convergence rates under a double-asymptotic regime, demonstrating the efficiency gains from joint estimation across subjects. Simulation studies confirm the accuracy and efficiency of the proposed method compared with existing alternatives. An application to resting-state EEG data from patients with first-episode psychosis reveals clinically meaningful associations between brain connectivity and cognitive performance.

\end{abstract}

\noindent%
{\it Keywords:} Brain connectivity; Conditional graphical model; Replicated high-dimensional time series; Spectral matrix; Spectral precision matrix
\vfill

\newpage
\spacingset{1.8} 

\section{Introduction}\label{sec-intro}

Graphical models for multivariate time series provide a powerful tool for characterizing 
conditional relationships among multiple time series and have been applied across diverse 
scientific domains. Examples include modeling brain connectivity 
using EEG or fMRI signals \citep{gao2018modeling, baek2021detecting, hadj2025discrete}, 
tracking influenza trends \citep{fiecas2019spectral}, and identifying causal dependencies in econometric systems \citep{granger1969investigating}. 
In the frequency domain, conditional dependencies are captured through the spectral precision matrix, 
defined as the inverse of the spectral density matrix \citep{brillinger1996remarks, dahlhaus2000graphical}. 
The off-diagonal entries of this matrix represent frequency-specific conditional relationships, 
providing an interpretable characterization of the underlying graphical structure across oscillatory components of a time series.

The development of graphical models for time series data has largely focused on estimating graphical structure from a 
single multivariate time series, with pioneering contributions by \citet{brillinger1996remarks}, \citet{dahlhaus2000graphical}, and \citet{eichler2012graphical}. 
Subsequent research extended these ideas to high-dimensional settings, leading to shrinkage, thresholding, and penalized estimators of spectral and spectral precision matrices \citep{bohm2009shrinkage, fiecas2014data, schneider2016partial, jung2015graphical, fiecas2019spectral, dallakyan2022time, krampe2025frequency, deb2024regularized}. 
Other extensions incorporate temporal evolution, such as time-varying graphical models \citep{kolar2010estimating, wang2019localizing, safikhani2022joint, basu2023graphical}. 
In addition, although not directly targeting frequency-domain graphical models, closely related work has studied covariance matrices, spectral matrices, and long-run covariance matrices, together with their inverses, for high-dimensional time series. 
For example, \citet{shu2019estimation} studied covariance and precision matrix estimation in the time domain for temporally dependent observations, 
\citet{sun2018large} proposed thresholded estimators for large spectral density and coherence matrices based on averaged periodograms, 
and \citet{baek2023local} introduced local Whittle estimators for high-dimensional long-run variance and precision matrices.
Despite these advances, these methods focus on a single multivariate time series, without accounting for covariates or replicated structures.
In many studies, however, data consist of multivariate time series observed across multiple subjects, each associated with covariates such as demographic or clinical characteristics, 
 giving rise to the notion of replicated multivariate time series \citep{krafty2017conditional, li2021conditional, li2025cepstral}. 
 This setting arises naturally in biomedical research, such as studies seeking to relate neural connectivity patterns to behavioral or clinical measures. 
 Analyzing such data requires modeling how the conditional dependence structure evolves with covariates.



A motivating example comes from a resting-state electroencephalographic (EEG) study involving 44 patients experiencing their first episode of psychosis (FEP) \citep{phalen2020non}. Abnormal neurophysiological activity is consistently observed in individuals with schizophrenia and has been linked to deficits in cognitive functioning. EEG recordings provide objective measurements of brain activity across multiple regions, while clinical assessments such as the Global Assessment of Functioning (GAF) \citep{aas2010global} and the Wechsler Abbreviated Scale of Intelligence \citep{raiford2018wechsler} quantify behavioral and cognitive performance. Understanding how brain connectivity networks vary with these measures can reveal biomarkers of disease progression and inform personalized interventions. However, estimating a separate graphical model for each subject fails to borrow strength across individuals, while pooling all data into a single model ignores heterogeneity and may obscure meaningful associations. Thus, there is a critical need for methods that flexibly incorporate covariate information to capture heterogeneity, while simultaneously leveraging shared information across individuals to improve estimation efficiency.

Joint estimation of multiple Gaussian graphical models improves efficiency by borrowing information across related populations. 
One line of work assumes samples belong to a small number of discrete classes and links the class-specific precision matrices through a joint penalty \citep{guo2011joint,danaher2014joint,ma2016joint} or a hierarchical prior  \citep{peterson2015bayesian}.
A second line of work instead allows the graphical structure to depend on continuous covariates through a regression-type formulation \citep{yin2011sparse, zhang2023high, niu2024covariate, wang2025high}. 
Both lines of work substantially improve estimation efficiency by borrowing information across samples, but all are developed for independent multivariate observations and do not consider multivariate time series data, where dependence exists not only across components but also across time.

Relatively few methods focus on estimating multiple graphical models for multivariate time series. \citet{qiu2022inference} proposed a hierarchical penalized nodewise regression method for inferring both population- and subject-specific graphical models from groups of time series, while \citet{lukemire2021bayesian} developed a Bayesian framework for jointly modeling multiple brain networks that also facilitates formal network comparisons. 
Both approaches focus on graphical modeling of groups of multivariate time series but do not incorporate continuous covariates. 
The method most closely related to ours is that of \citet{qiu2016joint}, which uses kernel smoothing to borrow information across covariate-ordered high-dimensional time series. 
However, that approach targets covariate-varying contemporaneous precision matrices, with theory developed under a VAR(1) assumption that can be restrictive for more complex temporal dynamics.
These existing approaches, including \citet{qiu2016joint,qiu2022inference,lukemire2021bayesian}, share a common limitation. 
They focus solely on contemporaneous precision matrices, which capture only instantaneous dependencies and fail to represent conditional relationships across lags \citep{basu2023graphical}.
Capturing conditional relationships across the entire time series, in addition to contemporaneous relationships, is crucial in many applications. For example, in our motivating study, EEG signals can be viewed as mixtures of activities generated by distinct underlying physiological processes. 
These processes are typically characterized by oscillatory patterns within specific frequency bands, such as delta (0.5–4 Hz), theta (4–8 Hz), and alpha (8–12 Hz), which hold important clinical significance. 
Consequently, there is a clear need to develop frequency-domain graphical models for replicated high-dimensional time series that can capture conditional relationships across the entire time series.

In this article, we develop a frequency-domain conditional graphical model for replicated multivariate time series that incorporates covariates. Similar to the approaches of \citet{qiu2016joint} and \citet{krafty2017conditional}, we assume that subjects can be naturally ordered by covariates and that their corresponding networks vary smoothly along this ordering. This assumption aligns well with our motivating study of resting-state EEG signals, where natural orderings arise from measures of cognitive functioning. Within this framework, the spectral precision matrices are treated as 
functions of both frequency and covariates. Variation in these functions with respect to the covariates provides a measure of association between covariates and graphical structures.   The proposed method can not only evaluate the entire covariate-dependent spectral precision matrix, but also facilitate inference on any function of the spectral precision matrices, including frequency-band-specific connectivity measures that are particularly relevant for applied analyses.  
We propose a kernel-based procedure that jointly smooths over both covariates and frequency to efficiently estimate multiple networks from replicated multivariate time series. 
We also establish convergence rates under a double-asymptotic regime, showing the benefit of estimating spectral precision matrices jointly by borrowing information across neighboring subjects through their covariates.

The remainder of the paper is organized as follows. 
Section 2 provides technical background on graphical models for single multivariate time series, 
including a brief review of the frequency-domain graphical models of \citet{dahlhaus2000graphical}. 
Section 3 introduces the proposed model for replicated multivariate time series, presents the kernel-based estimation procedure, and investigates its theoretical properties. Section 4 reports simulation results, and Section 5 illustrates the method through an application to resting-state EEG signals collected from patients experiencing their first episode of psychosis. Section 6 concludes with a discussion and directions for future research.



\section{Background: Frequency-domain Graphical Model for a Single Time Series}\label{sec-meth}

A graphical model \( G = (V, E) \) represents the relationships among the components of a \( p \)-dimensional vector process through a graph, where \( V = \{1, 2, \dots, p\} \) denotes the set of vertices and \( E \subseteq \{(j,k) \in V \times V\} \) denotes the set of edges connecting pairs of components that exhibit conditional dependence given all others.
 We focus on undirected graphical models, assuming that \( (j,k) \in E \) whenever \( (k,j) \in E \). 

Consider a $p$-dimensional weakly stationary multivariate time series $\X_t = (X_{1,t}, \dots, X_{p,t})^\intercal$, $t \in \mathbb{Z}$. Under weak stationarity, the autocovariance depends only on the lag and is given by
$\mathbf{\Gamma} (h) = \cov(\X_{t}, \X_{t-h}),~h=0, \pm 1, \pm 2, \cdots.$
If $\sum_{h=-\infty}^\infty |\Gamma_{j,k}(h)| < \infty$, the spectral density matrix of $\X_t$ is defined as
\[ \bbf(\omega) = \sum_{h=-\infty}^{\infty} \mathbf{\Gamma}(h) \exp(-2 \pi i \omega h), 
\] 
with the inverse relationship $\mathbf{\Gamma}(h) = \int_{-1/2}^{1/2} f(\omega) \exp(2 \pi i \omega h) d\omega.$ Here, $i=\sqrt{-1}$ is the imaginary unit. 
For each $\omega$, $\bbf(\omega)$ is a $p \times p$ non-negative definite, Hermitian, and periodic matrix. The spectral density matrix \(\bbf(\omega)\) can be interpreted as describing the contribution of oscillations at frequency \(\omega\) to the overall covariance structure of \(\X_t\).

\citet{dahlhaus2000graphical} showed that the partial correlations between $X_{j,t}$ and $X_{k,t}$ given all other series are captured by the spectral precision matrix $\bOmega(\omega) = \bbf^{-1}(\omega)$. In particular, $\Omega_{j,k}(\omega) = 0$ for all $\omega \in [-1/2,1/2]$ if and only if $X_{j,t}$ and $X_{k,t}$ are conditionally uncorrelated given all other series $X_{-\{j,k\},t}$. The edge set $E$ of the graphical model is therefore determined by all pairs $(j, k)$ such that $\Omega_{j,k}(\omega) \neq 0$ for some $\omega \in [-1/2,1/2]$, for $j,k=1,\cdots,p$. For non-Gaussian time series, this graph represents a partial correlation graph, whereas for Gaussian time series, it corresponds to a conditional independence graph. At a fixed frequency \(\omega\), the spectral precision matrix \(\bOmega(\omega)\) characterizes frequency-specific conditional relationships among the component series, independently of other frequencies.

Given a realization of $\X_t$, with $t=1,\cdots,T$, the discrete Fourier transform (DFT) of $\X_t$ is defined as 
$$
\mb d(\omega_s) = T^{-1/2} \sum_{t=1}^T \X_t \exp(-2\pi i \omega_s t),
$$
where $\omega_s = s/T$, $s=1,\cdots, S$, are the Fourier frequencies and $S=\lfloor (T-1)/2 \rfloor$. The periodogram $ \I(\omega) = \mb d(\omega) \mb d(\omega)^*$ provides an approximately unbiased but inconsistent estimate of $\bbf(\omega)$. To obtain a consistent estimator, one often applies frequency smoothing to the periodogram
$$
\widetilde{\bbf}(\omega_s) = \frac{1}{2M+1} \sum_{|m|\le M} \I (\omega_{s+m}).
$$
For high-dimensional time series, an estimator of $\mb \Omega(\omega)$ is then typically obtained either by applying a regularized inversion method, such as CLIME \citep{fiecas2019spectral}, to the smoothed spectral density estimator $\widetilde{\bbf}(\omega)$ or by optimizing a penalized Whittle likelihood, as in graphical Lasso \citep{jung2015graphical} and complex-valued graphical Lasso \citep{deb2024regularized}.


\section{Conditional Graphical Model for Replicated Time Series}

\subsection{The Model}

Building upon the framework for a single multivariate time series, 
we now introduce a conditional graphical model for replicated multivariate time series with covariates. 
Consider a collection of $p$-variate time series $\X_{n,t} = (X_{n,1,t} , \cdots, X_{n,p,t})^\intercal$ along with the real-valued covariates $U_n$, 
observed from $n = 1, \dots, N$ independent subjects. To investigate the association between the spectral matrix of $\X_{n,t}$ and the covariates $U_n$, 
\citet{krafty2017conditional} introduced the conditional spectral matrix. Without loss of generality, we assume that the subject-level covariate $U_n$, 
which may represent any meaningful ordering of the subjects, has been scaled to lie in $[0,1]$.
 The conditional spectral density matrix is defined as
\begin{equation}
\bbf(u, \omega) = \sum_{h=-\infty}^{\infty} \mathbf{\Gamma}(u,h) \exp(-2 \pi i \omega h),~ u \in [0,1],
\end{equation}
where $\mathbf{\Gamma}(u,h) = \cov(\X_{n,t}, \X_{n,t-h} \vert U_n =u )$ and $\sum_{h=-\infty}^\infty |\Gamma_{j,k}(u,h)| < \infty$.
For a fixed $u$, $\bbf(u, \omega)$ is periodic and Hermitian as a function of frequency. We assume that $\bbf(u, \omega)$ is continuous in both frequency $\omega$ and the scaled covariate $u$, which allows information to be borrowed across neighboring frequencies and subjects in estimating the spectral matrix. Under this assumption, increasing the number of subjects $N$ facilitates the investigation of local variations in the spectral structure around each
covariate level \citep{fiecas2016modeling}.

The primary objective of this article is to characterize the conditional relationships among the time series $\X_{n,t}$ given the covariate $U_n$. 
To this end, we consider the conditional spectral
precision matrix given $u$,
$
\bOmega(u,\omega)=\bbf^{-1}(u,\omega)
$.
We define the conditional global graph $G(u)=[V,E(u)]$, where $(j,k)\in E(u)$ if $\Omega_{jk}(u,\omega)\neq 0$ for some $\omega\in[-1/2,1/2]$.
We also define the conditional frequency-specific graph $G(u,\omega)=[V,E(u,\omega)]$, where $(j,k)\in E(u,\omega)$ if $\Omega_{jk}(u,\omega)\neq 0$. Thus, $G(u,\omega)$ characterizes partial relationships at frequency $\omega$, whereas $G(u)$ contains an edge whenever the corresponding relationship is present at any frequency. 
Consequently, estimating the conditional graphical model reduces to estimating $\bOmega(u,\omega)$, 
which allows us to make inferences about covariate- and frequency-specific partial relationships among the component series.
The graphical interpretation depends on Gaussianity. Under Gaussianity, $\Omega_{jk}(u,\omega)=0$ for all $\omega$ is equivalent to conditional independence between the component processes $X_{n,j,\cdot}$ and $X_{n,k,\cdot}$, given the remaining processes and $U_n=u$. Under non-Gaussianity, the same condition indicates zero partial spectral coherence. Thus, in the non-Gaussian setting, the conditional global graph $G(u)$ should be interpreted as a conditional partial-correlation graph rather than a conditional independence graph.


\subsection{Estimation}

Similar to the estimation approach in \citet{qiu2016joint}, we propose a kernel-based method for the estimation of the conditional spectral precision matrix. The procedure consists of two main steps. First, for a target covariate value \(u_0 \in [0,1]\), we construct a smoothed estimator of the conditional spectral matrix $\bbf(u_0, \omega)$, denoted by $\widehat{\bbf}(u_0, \omega)$. Second, we obtain the estimator of the conditional spectral precision matrix, $\widehat{\bOmega}(u_0, \omega)$, by inverting $\widehat{\bbf}(u_0, \omega)$ using the constrained $\ell_1$-minimization algorithm \citep{cai2011constrained}.

Suppose we observe multivariate time series 
$\mathbf{X}_{n,t}$
of length \(T\), for subjects \(n = 1, \dots, N\) and time points \(t = 1, \dots, T\). 
We first compute the subject-specific DFTs:
$$
\mb d_{n}(\omega_s) = T^{-1/2} \sum_{t=1}^T \X_{n,t} \exp(-2\pi i \omega_s t),
$$
where $\omega_s = s/T$, $s=1,\cdots, S$, are the Fourier frequencies and $S=\lfloor (T-1)/2 \rfloor$. Next, we construct smoothed estimates of the conditional spectral matrix:
\begin{equation} \label{est:spec}
\widehat{\bbf}(u_0,\omega_s)
=\sum_{n=1}^N
\frac{\mathcal K\left((u_n-u_0)/B\right)}
{\sum_{\ell=1}^N\mathcal K\left((u_\ell-u_0)/B\right)}
\widetilde{\bbf}(u_n,\omega_s).
\end{equation}
Here, $\widetilde{\bbf}(u_n,\omega_s)$ is the subject-specific frequency-smoothed periodogram
$
\widetilde{\bbf}(u_n,\omega_s)=1/(2M+1)\sum_{|m|\le M}\I_n(\omega_{s+m}),
$
with $\I_n(\omega_s)=\mb d_n(\omega_s)\mb d_n(\omega_s)^*.
$
 The kernel $\mathcal K$ is nonnegative and symmetric, and $B$ is the smoothing bandwidth. The normalized weights sum to one exactly. 
 Kernel design and conditions are stated in Section~\ref{sec:theoretical}, and bandwidth selection is discussed in Section~\ref{sec:tuning-parameters}. 
 It should be noted that \citet{fiecas2016modeling} estimates the evolutionary spectral matrix
by smoothing subject-specific periodograms across subjects without frequency averaging. In
contrast, we find that incorporating frequency averaging improves numerical performance
and leads to faster convergence rates.

After obtaining the estimate of the conditional spectral matrix $\widehat{\bbf}(u_0,\omega_s)$,  we estimate the conditional spectral precision matrix $\bOmega(u_0, \omega_s) = \bbf^{-1}(u_0,\omega_s)$. Under a suitable sparsity condition (see Section~\ref{sec:theoretical}), we estimate $\bOmega(u_0, \omega_s)$ by plugging the conditional spectral matrix  $\widehat{\bbf}^{(\text{re})}(u_0, \omega_s)$ into the constrained $\ell_1$-minimization (CLIME) algorithm of \cite{cai2011constrained} at each Fourier frequency, where 
\[
\widehat{\bbf}^{(\text{re})}(u_0,\omega_s) = 
\begin{pmatrix}
	\Re\{ \widehat{\bbf}(u_0,\omega_s)\} & \Im\{ \widehat{\bbf}(u_0,\omega_s)\} \\
	-\Im\{ \widehat{\bbf}(u_0,\omega_s)\} & \Re\{ \widehat{\bbf}(u_0,\omega_s)\}  
\end{pmatrix},
\]
following the isomorphism between complex and real matrices discussed in \cite{fiecas2019spectral}. Here, $\Re\{ \widehat{\bbf}(u_0,\omega_s)\}$ and $\Im\{ \widehat{\bbf}(u_0,\omega_s)\}$ denote the real and imaginary parts of $ \widehat{\bbf}(u_0,\omega_s)$, respectively. This formulation allows the application of CLIME to the complex-valued matrix $\widehat{\bbf}(u_0,\omega_s)$. Specifically, we obtain an initial estimator $\widetilde{\bOmega}^{\text{(re)}}(u_0, \omega_s)$ by solving the following optimization problem
\begin{equation} \label{est:inv}
\widetilde{\bOmega}^{\text{(re)}}(u_0, \omega_s) = \argmin_{  \bOmega^{\text{(re)}} \in \mathbb{R}^{2p \times 2p}} \sum_{jk} \left |\Omega^{\text{(re)}}_{j,k} \right |, \quad \text{subject to}~~  \left\|\widehat{\bbf}^{\text{(re)}}(u_0, \omega_s) \bOmega^{\text{(re)}} - \mathbf{I}_{2p}\right\|_{\max} \le \lambda,
\end{equation}
where $\lambda$ is a tuning parameter. Since the CLIME solution is not necessarily symmetric, we first apply 
the standard CLIME symmetrization of \citet{cai2011constrained} to $\widetilde{\bOmega}^{\text{(re)}}(u_0,\omega_s)$. Specifically, for each $j\ne k$, we set
$
\check{\Omega}^{\text{(re)}}_{j,k}
=
\check{\Omega}^{\text{(re)}}_{k,j}
=
\widetilde{\Omega}^{\text{(re)}}_{j,k}
I\!\left\{|\widetilde{\Omega}^{\text{(re)}}_{j,k}|
\le |\widetilde{\Omega}^{\text{(re)}}_{k,j}|\right\}
+
\widetilde{\Omega}^{\text{(re)}}_{k,j}
I\!\left\{|\widetilde{\Omega}^{\text{(re)}}_{j,k}|
> |\widetilde{\Omega}^{\text{(re)}}_{k,j}|\right\}.
$
We keep the diagonal entries unchanged. Equivalently, this step keeps, for each off-diagonal pair, the component with the smaller magnitude and assigns it symmetrically to both entries.
Denote the resulting symmetric estimator by $\check{\bOmega}^{\text{(re)}}(u_0,\omega_s)$. Because ordinary CLIME symmetrization need not preserve the complex block structure, define $\mathbf J_{\mathrm c}$ by $\mathbf J_{\mathrm c}(\mathbf a^\mathsf{T},\mathbf b^\mathsf{T})^\mathsf{T}=(\mathbf b^\mathsf{T},-\mathbf a^\mathsf{T})^\mathsf{T}$ for $\mathbf a,\mathbf b\in\mathbb R^p$, and set
\[
\widehat{\bOmega}^{\text{(re)}}(u_0,\omega_s)
=
\frac{1}{2}\left\{
\check{\bOmega}^{\text{(re)}}(u_0,\omega_s)
-\mathbf J_{\mathrm c}\check{\bOmega}^{\text{(re)}}(u_0,\omega_s)\mathbf J_{\mathrm c}
\right\}.
\]
By construction, $\widehat{\bOmega}^{\text{(re)}}(u_0,\omega_s)$ is symmetric and has the required complex-to-real block structure. Finally, we use the same isomorphism to recover the Hermitian $p\times p$ conditional spectral precision matrix $\widehat{\bOmega}(u_0,\omega_s)$ from $\widehat{\bOmega}^{\text{(re)}}(u_0,\omega_s)$.

Once $\widehat{\bOmega}(u_0, \omega_s)$ has been obtained, we apply a thresholding step to estimate the conditional frequency-specific graph $\widehat{G}(u_0,\omega_s) \in \{0,1\}^{p \times p}$ and the conditional global graph $\widehat{G}(u_0) \in \{0,1\}^{p \times p}$ as
\begin{equation} \label{est:cons}
\widehat{G}_{jk}(u_0,\omega_s) =
\begin{cases}
1, & |\widehat{\bOmega}_{j,k}(u_0, \omega_s)| > \kappa \\
0, & \text{otherwise},
\end{cases}~
\widehat{G}_{jk}(u_0) =
\begin{cases}
1, & |\widehat{\bOmega}_{j,k}(u_0, \omega_s)| > \kappa ~\text{for some}~ \omega_s\\
0, & \text{otherwise},
\end{cases}
\end{equation}
Here, $\kappa$ is a secondary tuning parameter. The estimated conditional global graph $\widehat G(u_0)$ is formed by taking the union over the observed Fourier grid and serves as a discrete summary of the conditional global graph $G(u_0)$. 
Following \citet{cai2011constrained}, we set $\kappa$ to be a small positive value, such as $10^{-5}$, which performs well in our simulation studies.

It should be noted that, after obtaining the kernel-based estimates of 
the conditional spectral matrix $\widehat{\bbf}(u_0,\omega)$,
a variety of methods can be used to estimate the corresponding conditional spectral precision matrices. 
These include the adaptive CLIME \citep{10.1214/13-AOS1171}, 
the graphical Lasso \citep{yuan2007model}, and the complex-valued graphical Lasso \citep{deb2024regularized}, 
among others. In this paper, we adopt CLIME \citep{cai2011constrained} due to its strong numerical performance, computational simplicity, and well-established theoretical guarantees.

\subsection{Tuning Parameter Selection}\label{sec:tuning-parameters}
We discuss the selection of the tuning parameters $M$, $B$, $\lambda$, and $\kappa$ for the proposed method.
First, for the frequency-smoothing parameter $M$, one possible data-driven approach is generalized cross-validation, as proposed by \citet{ombao2001automatic}. 
In our numerical studies and real-data application, however, we set $M=\lfloor \sqrt{T}\rfloor$, motivated by the results in Theorem 10.4.1 of \citet{brockwell1991time}. 
This choice satisfies $M\rightarrow\infty$ and $M/T\rightarrow 0$ as $T\rightarrow\infty$, while keeping the computation manageable.
Second, for the kernel estimator in \eqref{est:spec}, we recommend the following theory-guided plug-in bandwidth:
$B=\min\left \{1, \left((M/T)\sqrt{\log p/(NM)}\right)^{1/2} \right \}$.
Third, we select the CLIME frequency-specific tuning parameter $\lambda$ using an EBIC-type criterion motivated by \citet{foygel2010extended}, 
\[
\mathrm{EBIC}_\lambda(\widehat{\bOmega}) 
= \sum_{n=1}^N
\left[
-2\mathcal{L}(\widehat{\bOmega}(u_n,\omega_s))
 +2|\widehat{E}(u_n,\omega_s)|\log N
 +4\rho |\widehat{E}(u_n,\omega_s)|\log p
\right],
\]
where
$
\mathcal{L}(\widehat{\bOmega}(u_n,\omega_s))
=
\log\det\widehat{\bOmega}(u_n,\omega_s)
-
\mb d_n(\omega_s)^*
\widehat{\bOmega}(u_n,\omega_s)
\mb d_n(\omega_s)
$
is the log Whittle likelihood \citep{whittle1952simultaneous}, $\widehat{E}(u_n,\omega_s)$ is the estimated edge set of the candidate conditional frequency-specific graph corresponding to $u_n$, and $\rho \in [0,1]$ is the EBIC parameter. EBIC reduces to BIC when $\rho=0$. 
In our analysis, we set $\rho=0.5$, as recommended by \citet{foygel2010extended}. 
Other approaches in the graphical model literature for selecting $\lambda$, 
including stability-based methods that rely on subsampling \citep{liu2010stability, meinshausen2010stability}, can also be used in our setting. We refer readers to these works for further details.
Finally, the thresholding parameter $\kappa$ is used only as a small numerical threshold for graph construction, and  
we set $\kappa=10^{-5}$.

\subsection{Theoretical Properties}\label{sec:theoretical}

In this section, 
we provide the theoretical properties of the proposed estimators in \eqref{est:spec}, \eqref{est:inv}, and \eqref{est:cons} under a double-asymptotic framework, where both the dimension $p$ and the sample sizes $(T,N)$ are allowed to diverge. Here is some frequently used notation. For a vector $\V=(V_1, \cdots, V_p)^{\intercal} \in \mathbb{C}^p$, we denote $\|\mathbf{V}\|_q := \left( \sum_{j=1}^p |V_j|^q \right)^{1/q}$ as the $\ell_q$-norm of $\mathbf{V}$.  For a $p \times p$ matrix $\A = [A_{j,k}]_{j,k=1,\cdots,p}$, the $\ell_q$-norm is
$
\| \A\|_q := \max_{\mathbf{V}:\,\|\mathbf{V}\|_q \leq 1} \| \A \mathbf{V}\|_q,
$
the $\ell_{\max}$ norm of $\A$ is $\| \A \|_{\max} = \max_{j,k} |A_{j,k}|$, and the Frobenius norm of $\A$ is  $\| \A \|_{\text{F}} = \sqrt{\tr(\A^*\A)}$,
 where $\tr(\A)=\sum_{j=1}^p A_{j,j}$ is the trace of $\A$. 
 
Before presenting our main theoretical results, we introduce the necessary assumptions
required for the subsequent analysis.
\begin{assumption} \label{temp}
Let $\X_{n,t}$ be a $p$-dimensional zero-mean second-order stationary Gaussian time series with 
autocovariance function satisfying 
$ \theta = \sum_{h=-\infty}^\infty |h|\,|\Gamma_{j,k}(u,h)| < \infty$ for all $u \in [0,1]$.
\end{assumption}

\begin{assumption} \label{conti}

$\bbf(u,\omega)$ is twice continuously differentiable with respect to $u$ and $\omega$. 
There exists an absolute constant $C_1<\infty$ such that, for all $u\in[0,1]$,
all Fourier frequencies $\omega$, and all $j,k=1,\cdots,p$,
$
|\partial f_{j,k}(u,\omega)/\partial u |
\le C_1.
$

\end{assumption}

\begin{assumption} \label{ass:kernel}
The kernel $\mathcal K$ is nonnegative, symmetric, and supported on $[-1,1]$, and satisfies
\begin{equation}\label{kernel}
\sup_v\mathcal K(v)\le C_K<\infty~ \text{and}~
\int_{-1}^1\mathcal K(v)\,dv=1.
\end{equation}
At each fixed target $u_0\in[0,1]$, the covariate design and bandwidth sequence satisfy, for all sufficiently large $N$,
\begin{equation}\label{eq:design-coverage}
c_D NB\le\sum_{n=1}^N\mathcal K\left(\frac{u_n-u_0}{B}\right)\le C_D NB,
\end{equation}
where $0<c_D\le C_D<\infty$ are constants independent of $N,T$, and $p$. 
\end{assumption}

\begin{assumption} \label{ass:kernel2}
The bandwidths satisfy $B\to0$, $NB\to\infty$, $M\to\infty$, and $M/T\to0$ as $N,T\to\infty$.
\end{assumption}

Assumption \ref{temp} controls temporal dependence uniformly across subjects and component pairs.
Assumption \ref{conti} is standard in the spectral analysis of replicated time series \citep{fiecas2016modeling, krafty2017conditional, li2021conditional}, allowing the borrowing of information across neighboring frequencies and subjects when estimating the conditional spectral matrix. 
The conditions in \eqref{kernel} of Assumption \ref{ass:kernel} impose standard regularity requirements on the kernel function $\mathcal{K}(\cdot)$, which are satisfied by many commonly used kernels, such as the triangular and Epanechnikov kernels. 
The local coverage condition in \eqref{eq:design-coverage} ensures a positive normalization denominator of order $NB$. 
Assumption \ref{ass:kernel2} ensures shrinking smoothing neighborhoods with increasing numbers of contributing observations.
Note that the theoretical results established in this paper rely on Gaussianity, specifically through the concentration inequality for quadratic forms used to control the stochastic error of the smoothed periodogram. 
Extending these results to non-Gaussian processes would require corresponding concentration bounds under additional tail and dependence conditions, such as sub-Gaussian innovations or suitable finite-moment and mixing assumptions. 
Such extensions would be an important direction for future work. Nevertheless, the estimation procedure itself does not require a Gaussian likelihood and can be computed for non-Gaussian data with well-defined second-order structure.

We first establish an estimation error bound for the normalized conditional spectral estimator $\widehat{\bbf}(u_0,\omega_s)$.
\begin{theorem}\label{thm:normalized-spectral}
Suppose Assumptions \ref{temp}-\ref{ass:kernel2} hold, with $\log p=o(NM)$. If the deterministic bandwidth is set to
$
B=\left((\vartheta+M/T)\sqrt{\frac{\log p}{NM}}\right)^{1/2},
$
then, for any fixed $u_0\in[0,1]$ and any fixed Fourier frequency $\omega_s$,
\[
\left\|\widehat{\bbf}(u_0,\omega_s)-\bbf(u_0,\omega_s)\right\|_{\max}
=O_p\left\{
\left((\vartheta+M/T)\sqrt{\frac{\log p}{NM}}\right)^{1/2}
+\frac{M}{T}
\right\},
\]
where $\vartheta=\sup_{u\in[0,1]}\max_j|f_{j,j}(u,\omega_s)|$. The Fourier frequencies are $\omega_s=s/T$, $s=1,\ldots,S$, with \mbox{$S=\lfloor(T-1)/2\rfloor$}.
\end{theorem}

Under an additional sparsity assumption, we establish precision-matrix estimation error bounds and sufficient conditions for conditional frequency-specific graph recovery.
\begin{assumption} \label{sparse}
The matrix $\bOmega^{\text{(re)}}(u,\omega)$ belongs uniformly over $u$ and $\omega$ to the class
$
\mathcal{P}(q,d,R_p) = \{ \bOmega^{\text{(re)}} \in \mathbb{R}^{2p \times 2p}: 
\max_{1 \leq k \leq 2p} \sum_{j=1}^{2p} |\Omega^{\text{(re)}}_{j,k}|^q \leq d, \ \|\bOmega^{\text{(re)}}\|_1 \leq R_p\},$
where $0 \le q < 1$, and $d$ and $R_p$ are potentially diverging as $N$, $T$, and $p$ grow. 
\end{assumption}
Assumption \ref{sparse} is a common condition for sparsity in the literature \citep{cai2011constrained}. 
 For $q=0$, the class $\mathcal{P}(0,d,R_p)$ corresponds to real-embedded matrices with the number of non-zero entries in each column at most $d$ and bounded $\ell_1$-norm. The condition is stated for $\bOmega^{\text{(re)}}(u,\omega)$ because the CLIME estimator is computed after the complex-to-real embedding.
\begin{theorem}\label{thm:normalized-precision}
Suppose Assumptions \ref{temp}--\ref{sparse} hold, with $p\to\infty$ and $\log p=o(NM)$. Then, for any fixed $u_0\in[0,1]$ and fixed Fourier frequency $\omega_s$, choose a sufficiently large constant $C_2>0$, depending only on $q$, and set
$
\lambda=C_2R_p\left[
\left\{(\vartheta+M/T)\sqrt{\frac{\log p}{NM}}\right\}^{1/2}
+\frac{M}{T}
\right].
$
We have
\[
\|\widehat{\bOmega}(u_0,\omega_s)-\bOmega(u_0,\omega_s)\|_2
=O_p\left\{R_p^{2-2q}d
\left[
\left\{(\vartheta+M/T)\sqrt{\frac{\log p}{NM}}\right\}^{1/2}
+\frac{M}{T}
\right]^{1-q}\right\}.
\]
Furthermore, if $\bOmega^{\text{(re)}}(u_0,\omega_s)\in\mathcal P(0,d,R_p)$ and
$
\min_{j,k:\,|\Omega_{j,k}(u_0,\omega_s)|\ne0}
|\Omega_{j,k}(u_0,\omega_s)|\ge2\kappa,
$
with
$
R_p^2\left[
\left\{(\vartheta+M/T)\sqrt{\frac{\log p}{NM}}\right\}^{1/2}
+\frac{M}{T}
\right]=o(\kappa),
$
then the conditional frequency-specific graph is consistently recovered:
\[
\mathbb P\{\widehat G(u_0,\omega_s)\ne G(u_0,\omega_s)\}=o(1).
\]
\end{theorem}

The conditions in Theorem 2 show how weaker signals and denser conditional frequency-specific graphs affect recovery. 
Because exact recovery of the conditional frequency-specific graph additionally requires the minimum-signal condition $|\Omega_{j,k}(u_0,\omega_s)| \ge 2\kappa$, nonzero entries whose magnitude is close to the entrywise estimation error may fall below $\kappa$ and be missed. Its recovery is therefore more demanding than precision-matrix estimation alone when signals are weak. 
The density of this graph is related to the sparsity level $d$ and 
$R_p$ in Assumption \ref{sparse}, both of which enter the estimation error rate directly. Larger $d$ or $R_p$ inflate the spectral-norm error and make exact recovery harder as well. 
In both cases, larger $N$ or $T$ is needed to maintain comparable estimation and recovery accuracy as signals weaken or these graphs become denser.


\section{Simulation Studies}

In this section, we assess the finite-sample performance of the proposed method through
simulation studies. Specifically, we generate replicated multivariate time series with dimension $p = 50$, number of subjects $N = 50, 100$, and time series length $T = 100, 1000$.
 Across all simulation settings, the underlying processes are assumed to evolve smoothly with respect to a covariate $U \in [0,1]$. Specifically, the covariate values are equally spaced over $[0,1]$, such that $u_1 = 0$ and $u_n = (n-1)/(N-1)$ for $n = 2, \ldots, N$. 
 For comparison, we include the sparse inverse periodogram estimator (SIPE) of \citet{fiecas2019spectral}  and the complex-valued graphical Lasso (CGLasso) of \citet{deb2024regularized}. Both methods ignore covariate effects and estimate the spectral precision matrix for each time series independently. 
 In addition, we include a modified SIPE approach based on grouping subjects by covariate quantiles (groupSIPE). Subjects are ordered by the covariate and partitioned into ten approximately equal-sized quantile groups. 
 Within each group, the subject-specific smoothed periodograms are averaged before applying CLIME. 
 All methods involve frequency smoothing. Therefore, to ensure a fair comparison, we set the smoothing parameter to 
 $M = \lfloor\sqrt{T}\rfloor$ for all methods. 
To quantify estimation accuracy, we compute the average Frobenius error (AFE) across Fourier frequencies:
$
\text{AFE} = \frac{1}{S} \sum_{s=1}^S \| \widehat{\bOmega}(u_0,\omega_s) - \bOmega(u_0, \omega_s) \|_F.
$
To evaluate how well the proposed method recovers the underlying sparsity pattern, we consider the area under the receiver operating characteristic curve (ROC). In all settings, our primary interest lies in estimating the conditional frequency-specific graphs at $u_0 = 0$, since boundary points typically present the greatest challenges for accurate estimation. Results for the proposed method at the interior point $u_0=0.5$ are reported in Section~S2.2 (Figure~S2) of the Supplementary Materials.

\subsection{Simulation Examples}

\begin{itemize}
\item {\it Example 1}. We adopt a covariate-dependent vector autoregressive (VAR) model in \cite{qiu2016joint}. Specifically, the $p$-dimensional time series $\{\X_{n,t}\}_{t=1}^T$ follows a VAR(1) process:
\[
\X_{n,t} = \mathbf{A}\X_{n,(t-1)} + \mb \epsilon_{n,t}(u_n), \quad 
\text{for } n = 1, \ldots, N, \quad t = 2, \ldots, T,
\]
where the coefficient matrix $\mathbf{A}$ is diagonal with entries independently drawn from $\mathrm{Unif}[0.25, 0.75]$.
The innovations are distributed as $\boldsymbol{\epsilon}_{n,t}(u_n) \sim N_p(0,\boldsymbol{\Theta}^{-1}(u_n))$, 
where $\boldsymbol{\Theta}(u_n)$ denotes the covariate-dependent precision matrix. 
The corresponding true conditional spectral matrix is given by
$
\bbf(u_n, \omega) 
= \mathbf{A}^{-1}(\omega)\, \boldsymbol{\Theta}^{-1}(u_n)\, \mathbf{A}^{-1}(\omega)^{*}$, where
$
\mathbf{A}(\omega) = \mathbf{I}_p - \mathbf{A} \exp(-2\pi i \omega).
$
To construct $\boldsymbol{\Theta}(u_n)$, we first randomly select $d_{\text{fix}} = 200$ edges from the $p(p-1)/2$ possible off-diagonal entries, whose values are drawn from $\mathrm{Unif}[-0.3, -0.1]$ and remain constant across $u$.
Next, we randomly select $d_{\text{decay}}=100$ and $d_{\text{grow}}=100$ edges that gradually vanish or emerge, respectively, as $u$ varies.
For each of the $d_{\text{decay}}$ edges, the entry starts at a value drawn from $\mathrm{Unif}[-0.3, -0.1]$ at $u=0$ and approaches $0$ linearly as $u$ increases, while for each of the $d_{\text{grow}}$ edges, the entry starts at $0$ at $u=0$ and changes linearly to a value drawn from $\mathrm{Unif}[-0.3, -0.1]$.

\item {\it Example 2}. Following \cite{fiecas2019spectral}, we consider a covariate-dependent VAR(1) model of the form
\[
\X_{n,t} = \mathbf{A} (u_n) \X_{n,(t-1)} + \mb \epsilon_{n,t}, \quad 
\text{for } n = 1, \ldots, N, \quad t = 2, \ldots, T,
\]
where $\boldsymbol{\epsilon}_{n,t}$ are Gaussian innovations with zero mean and identity covariance matrix, and $\mathbf{A}(u_n)$ denotes the covariate-dependent coefficient matrix.
For $u_1$, the matrix $\mathbf{A}(u_1)$ is specified to be banded, with diagonal entries equal to $0.5$. For each row $j \in \{1, \ldots, p-2\}$, the $(j+1)$th and $(j+2)$th columns are set to $-0.3$ and $0.2$, respectively.
For the remaining matrices $\mathbf{A}(u_n)$, $n = 2, \ldots, N$, we randomly select $d_{\text{decay}} = 50$ off-diagonal entries from $\mathbf{A}(u_1)$ whose magnitudes decay linearly to zero as $u$ increases.
The corresponding true conditional spectral matrix is then given by
$
\bbf(u_n, \omega) = \mathbf{A}^{-1}(u_n, \omega)  \mathbf{A}^{-1}(u_n, \omega)^{*},
$
where $\mathbf{A}(u_n, \omega) = \mathbf{I}_p - \mathbf{A}(u_n) \exp(-2\pi i \omega)$.

\item {\it Example 3}. We consider a covariate-dependent ARMA(2,2) process, similar to the models used in \cite{deb2024regularized} and \cite{wilms2023sparse}. We let
\[
\X_{n,t} = \mathbf{A}_1 \X_{n,t-1} + \mathbf{A}_2 \X_{n,t-2} + \mb \epsilon_{n,t} + \mathbf{B}_1(u_n) \mb \epsilon_{n,t-1} + \mathbf{B}_2(u_n) \mb \epsilon_{n,t-2},
\]
where $\boldsymbol{\epsilon}_{n,t}$ are normally distributed with zero mean and identity covariance matrix.
For the autoregressive coefficients, we set $\mathbf{A}_1 = 0.4\,\mathbf{I}_p$ and $\mathbf{A}_2 = 0.2\,\mathbf{I}_p$, where $\mathbf{I}_p$ denotes the $p \times p$ identity matrix.
The moving-average coefficients are specified as block-diagonal matrices.
At $u_1$, each $5 \times 5$ block of $\mathbf{B}_1(u_1)$ and $\mathbf{B}_2(u_1)$ is defined as $1.5(\mathbf{I}_5 + \mathbf{J}_5)$ and $0.75(\mathbf{I}_5 + \mathbf{J}_5)$, respectively, where $\mathbf{J}_p$ denotes the $p$-dimensional matrix of ones.
For the remaining matrices $\mathbf{B}_1(u_n)$ and $\mathbf{B}_2(u_n)$, $n = 2, \ldots, N$, we randomly select five block matrices and allow their off-diagonal entries to decay linearly to zero as $u$ increases.
\end{itemize}
\subsection{Simulation Results}

\begin{figure}[h]
    \centering
    \includegraphics[width=\textwidth]{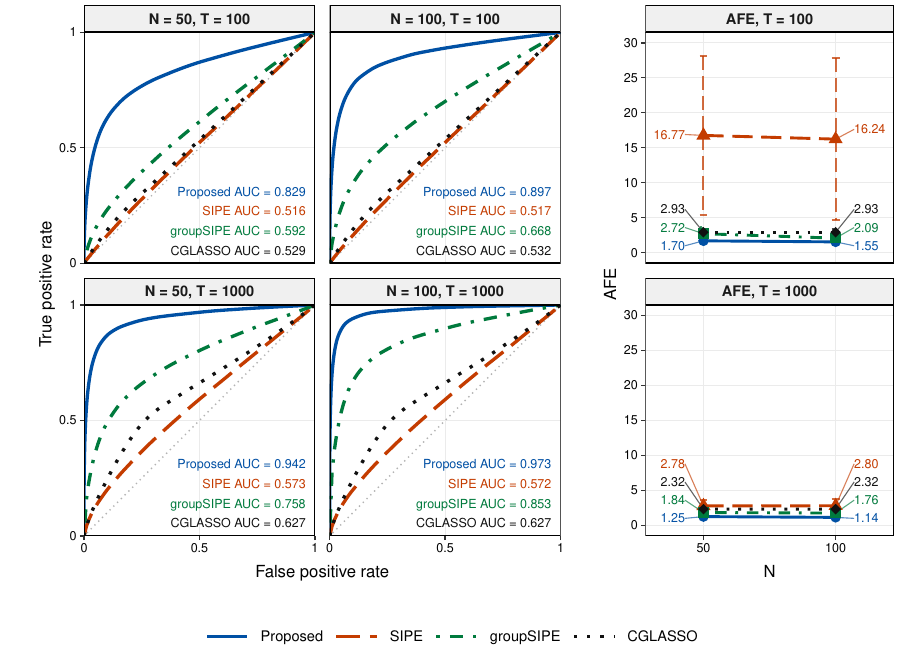}
    \caption{Simulation results of Example 1 ($u_0=0$): ROC curves (left) and mean AFE (right). }
    \label{fig:example1_roc_amse}
\end{figure}

\begin{figure}[h]
    \centering
    \includegraphics[width=\textwidth]{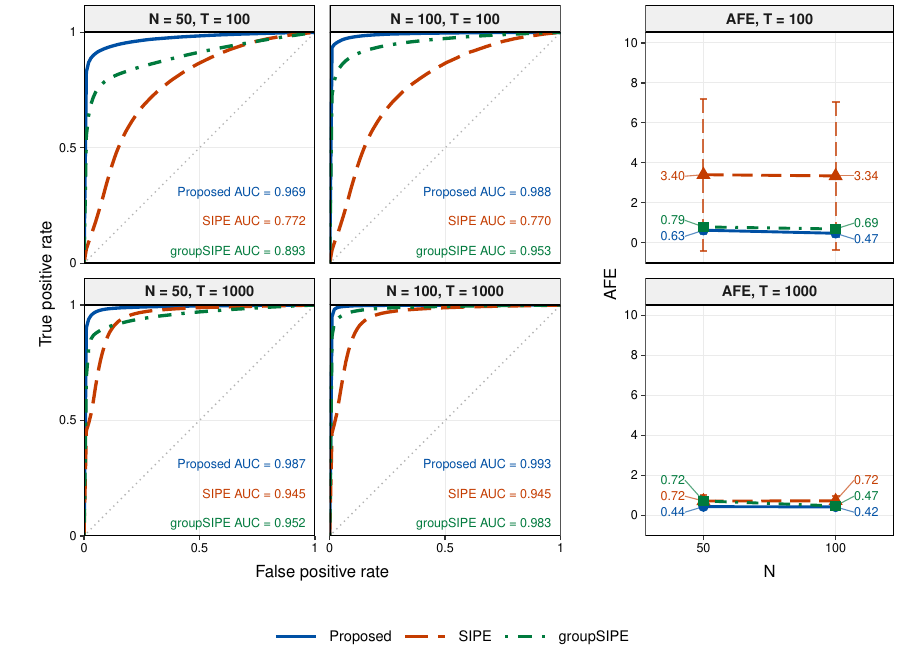}
    \caption{Simulation results of Example 2 ($u_0=0$): ROC curves (left) and mean AFE (right). }
    \label{fig:example2_roc_amse}
\end{figure}

\begin{figure}[h]
    \centering
    \includegraphics[width=\textwidth]{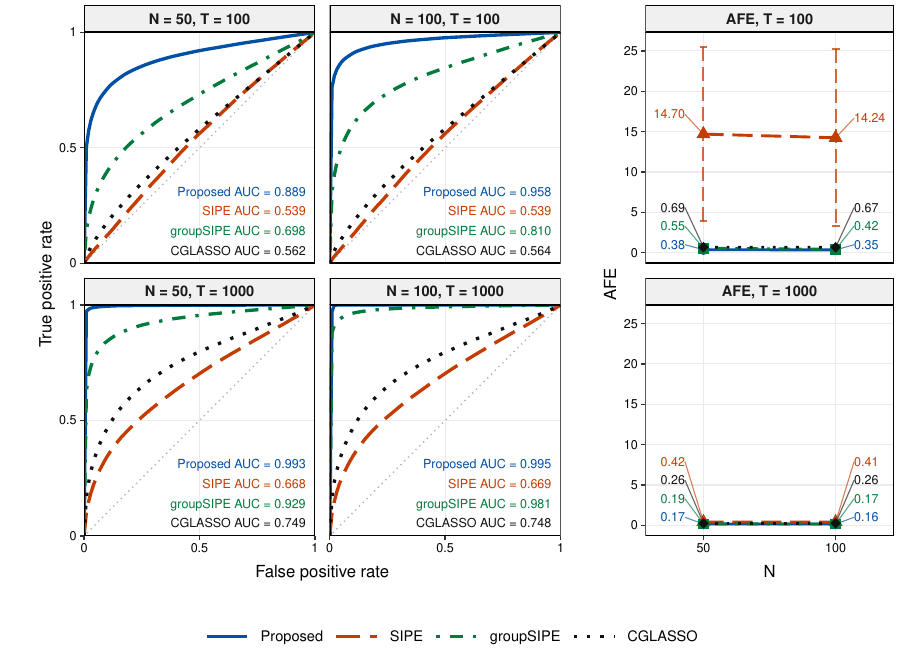}
    \caption{Simulation results of Example 3 ($u_0=0$): ROC curves (left) and mean AFE (right). }
    \label{fig:example3_roc_amse}
\end{figure}

All results are based on 200 independent replications. Figures~\ref{fig:example1_roc_amse}-\ref{fig:example3_roc_amse} summarize ROC curves and mean AFE for Examples 1-3 across the four combinations of $N$ and $T$. 
ROC curves are averaged over frequencies and replications. The figures report mean AFE with error bars indicating $\pm2$ standard deviations across replications. 
Across all settings, the proposed method achieves the lowest mean AFE and the highest area under the displayed ROC curve (AUC) among the methods compared. Grouping subjects by covariate quantiles (groupSIPE) improves edge recovery over SIPE and generally reduces AFE. 
The proposed method further improves on groupSIPE in both measures, which supports using continuous kernel weighting across covariates. CGLasso yields higher AUCs than SIPE in Examples 1 and 3, but remains below the proposed method and groupSIPE.
\footnote{CGLasso is omitted from Example 2 because of convergence failures at smaller regularization parameters.} 
Increasing either $N$ or $T$ improves estimation accuracy and edge recovery for both the proposed method and groupSIPE. SIPE and CGLasso benefit mainly from longer time series and show little change as $N$ increases. This demonstrates the advantage of borrowing information from neighboring time series conditional on the covariates.

\section{Analysis of Resting-state EEG Signals}

We apply the proposed method to the resting-state EEG study of 44 patients experiencing first-episode psychosis (FEP), introduced in Section~\ref{sec-intro}. Twenty seconds of eyes-open EEG were recorded using a 60-channel low-impedance cap (10--10 system) at 1000 Hz. We examine how conditional brain connectivity varies with Global Assessment of Functioning (GAF) scores, with higher scores indicating better psychological, social, and occupational functioning.

Following the preprocessing procedures described in \cite{redwan2024power}, 
EEG signals were downsampled to 50 Hz, demeaned, standardized to unit variance, and band-pass filtered (0.5–25 Hz). 
Independent component analysis (fastICA) \citep{hyvarinen1999fast} was applied to remove eye-blink and heartbeat artifacts. 
This results in a $60$-dimensional EEG time series of length $T = 1000$ for each subject. Further details on preprocessing steps are provided in \cite{redwan2024power}.  
In our analysis, we set $\rho=0.5$ and $M=\lfloor\sqrt{T}\rfloor$. 
To assess the sensitivity of the EBIC selection of $\lambda$, we recalculated the frequency-specific EBIC for $\rho\in\{0,0.25,0.5,0.75,1\}$. All five choices of $\rho$ yielded identical selected values of $\lambda$ at every evaluated frequency.
We also considered a range of values of $\kappa$ from $10^{-6}$ to $10^{-4}$ and found that the estimated overall patterns of graphs are stable across this range.
In the analysis of resting-state EEG signals, brain networks at two frequency bands are commonly considered: delta (0.5–4 Hz) and theta (4–8 Hz). For example, the theta band-collapsed conditional spectral precision matrix is computed as $\sum_{\omega_k \in (4, 8)} |\widehat{\bOmega}(u, \omega_k) |$.

\begin{figure}[http]
    \centering
    \vspace{-2cm}
    \begin{subfigure}[b]{0.5\textwidth}
        \includegraphics[width=0.92\textwidth]{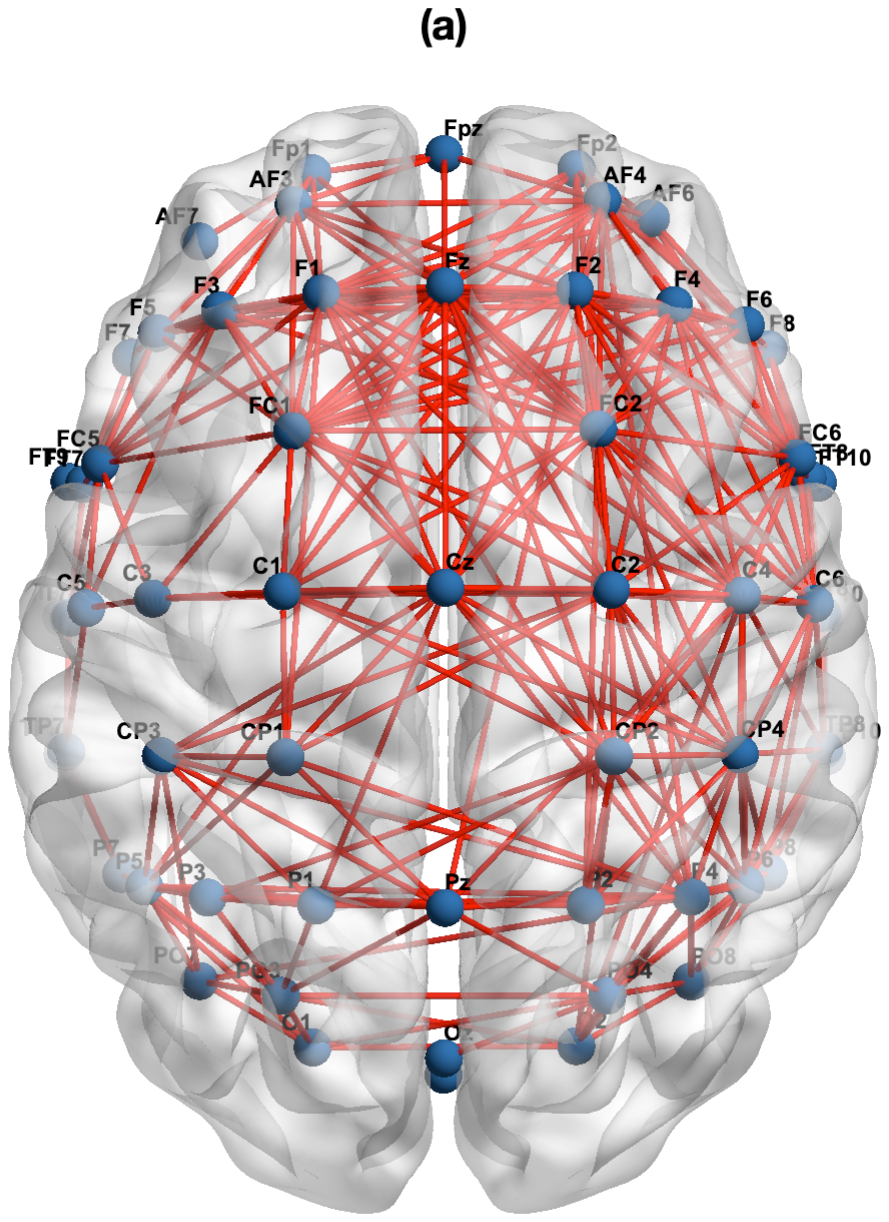}
        \label{fig:eeg-delta025}
    \end{subfigure}
    \hspace{-6cm}
    \hfill
    \begin{subfigure}[b]{0.5\textwidth}
        \includegraphics[width=0.92\textwidth]{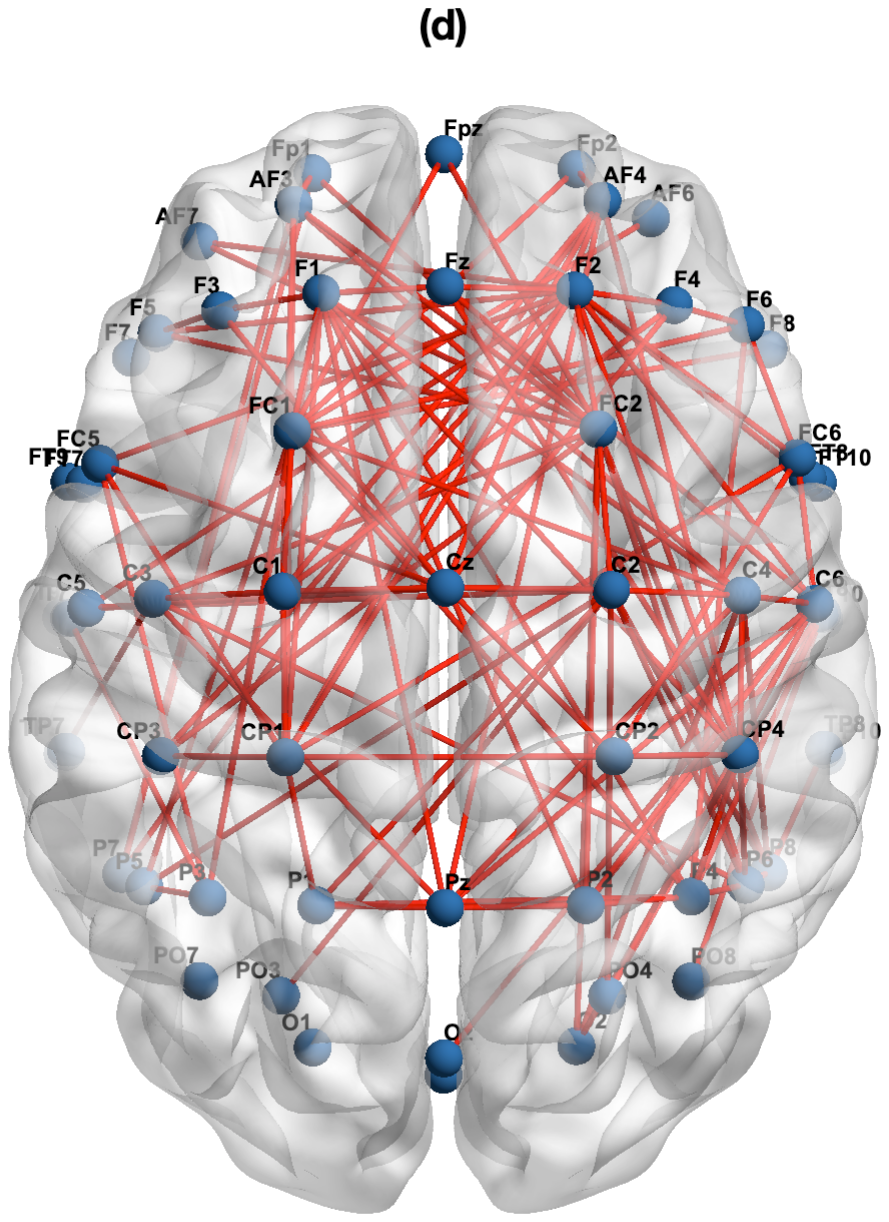}
        \label{fig:eeg-theta025}    
    \end{subfigure}
    \vspace{-3.2cm} 

    \begin{subfigure}[b]{0.5\textwidth}
        \includegraphics[width=0.92\textwidth]{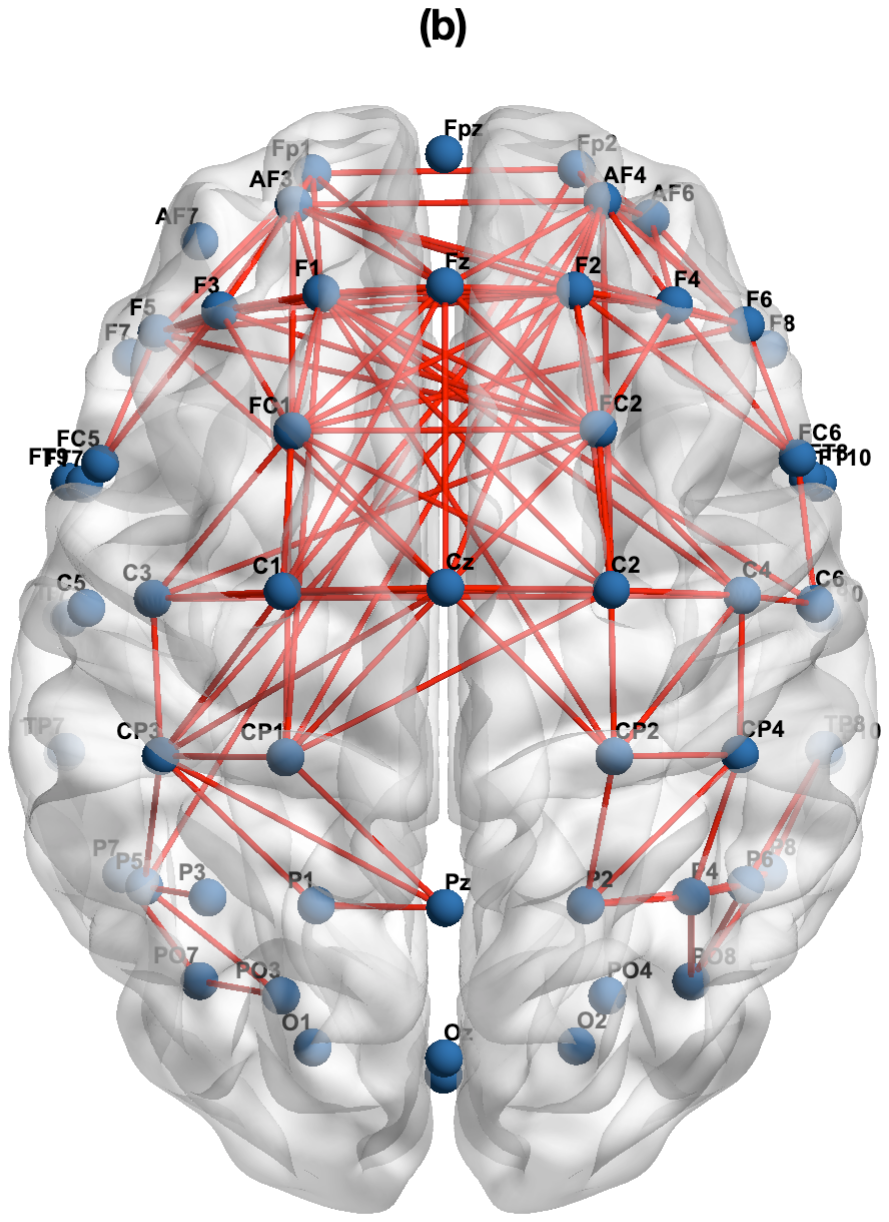}
        \label{fig:eeg-delta050}
    \end{subfigure}
    \hspace{-2cm}
    \hfill
    \begin{subfigure}[b]{0.5\textwidth}
        \includegraphics[width=0.92\textwidth]{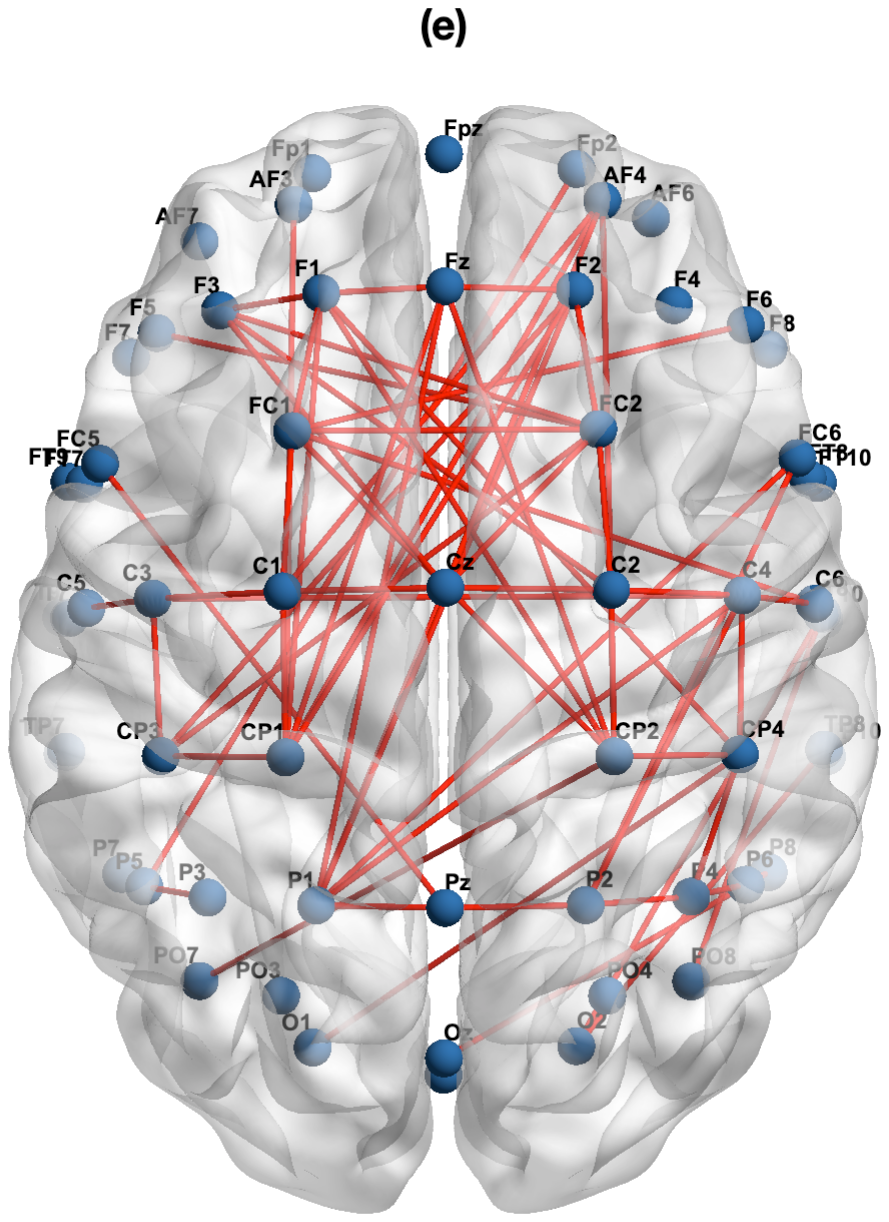}
        \label{fig:eeg-theta050}
    \end{subfigure}
    
    \vspace{-3.2cm} 

    \begin{subfigure}[b]{0.5\textwidth}
        \includegraphics[width=0.92\textwidth]{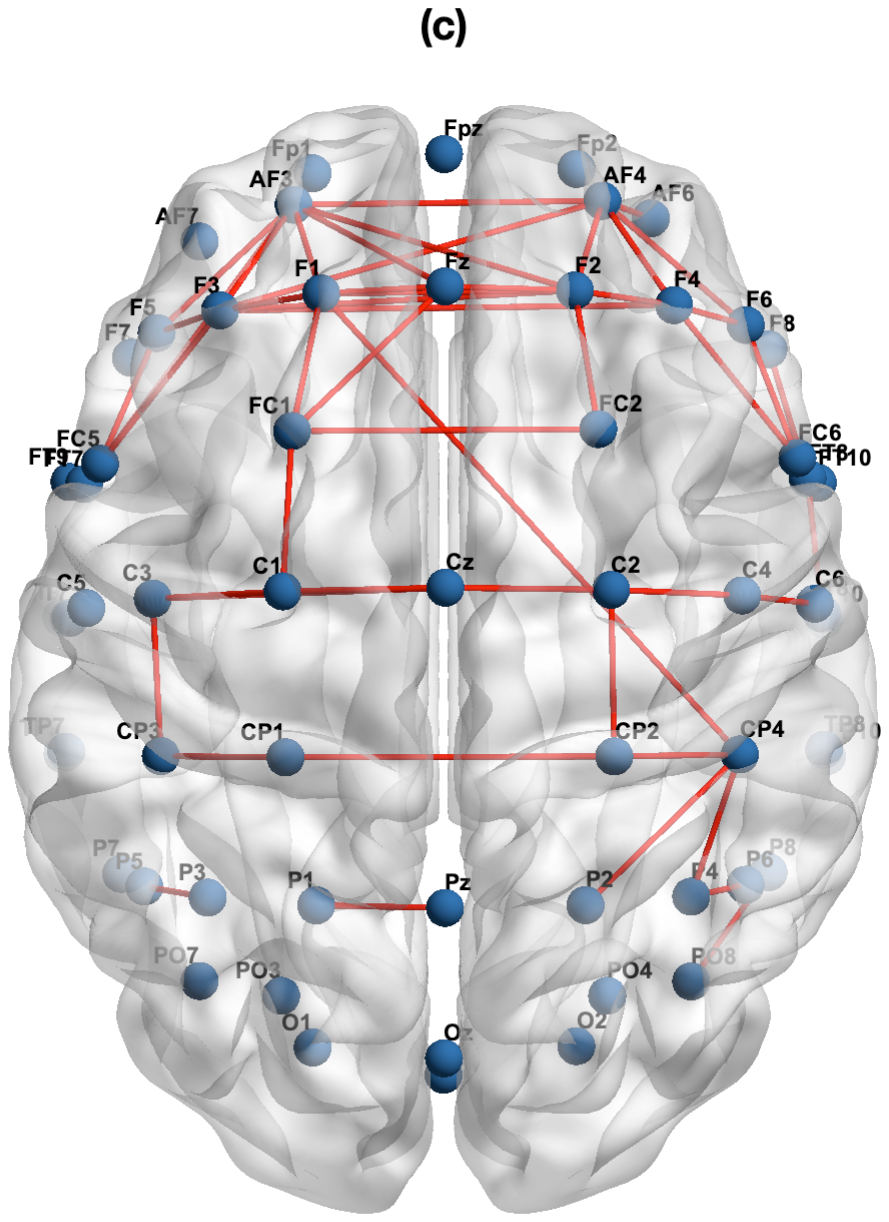}
        \label{fig:eeg-delta075}
    \end{subfigure}
    \hspace{-2cm}
    \hfill
    \begin{subfigure}[b]{0.5\textwidth}
        \includegraphics[width=0.92\textwidth]{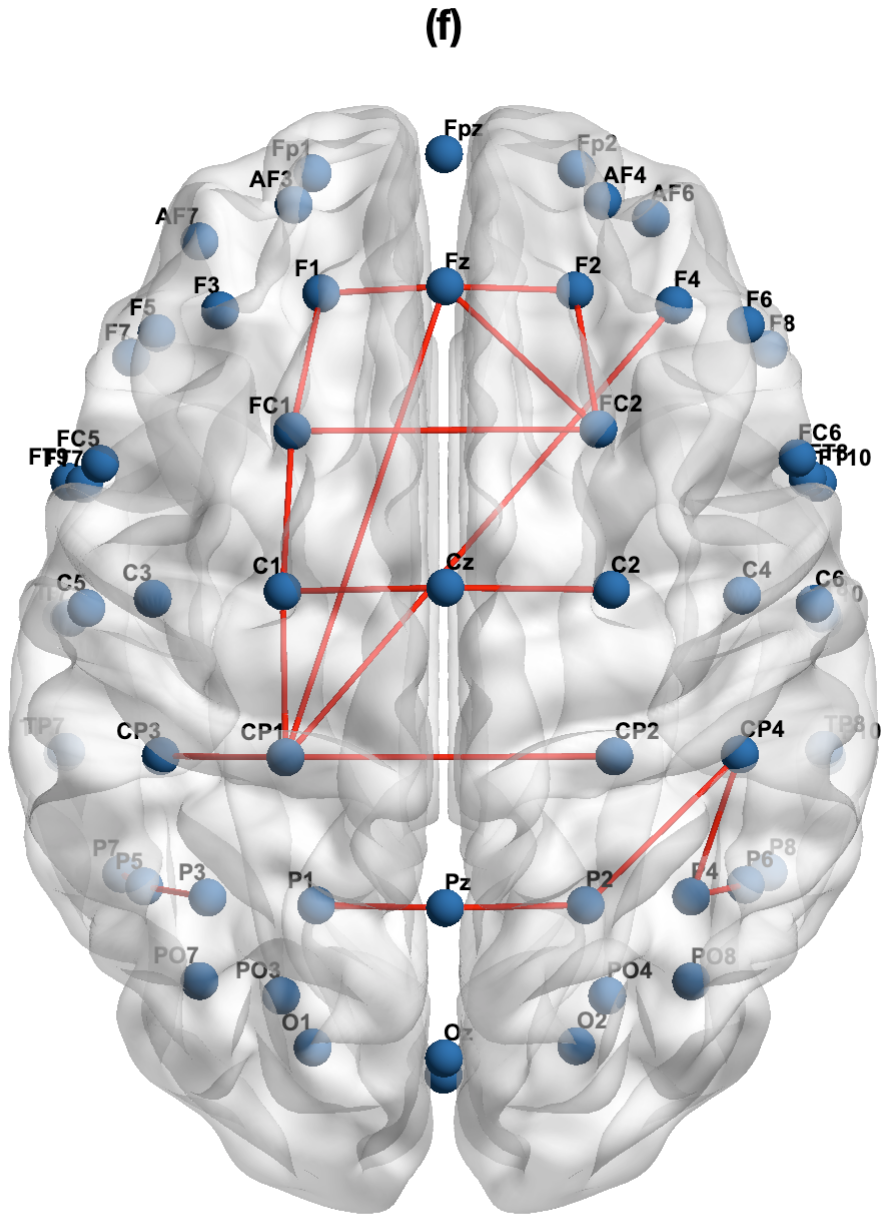}
        \label{fig:eeg-theta075}
    \end{subfigure} 
    \vspace{-2cm} 

    \caption{Estimated conditional band-collapsed brain connectivity networks at GAF scores $u=0.25$ (top), $u=0.50$ (middle), and $u=0.75$ (bottom). (a)-(c) brain connectivity in the delta band;  (d)-(f) brain connectivity in the theta band.}
    \label{fig:conn}
\end{figure}

Figure~\ref{fig:conn} displays the estimated conditional band-collapsed brain connectivity networks across three GAF values ($u = 0.25, 0.50, 0.75$) for the delta ((a)-(c)) and theta ((d)-(f)) frequency bands. 
It is clear that overall connectivity progressively declines with increasing GAF scores in both frequency bands. 
Specifically, at lower GAF ($u = 0.25$), connectivity is widespread, particularly among frontal and central electrodes, suggesting global synchronization during lower functional states.
 As GAF increases ($u = 0.50$), the networks become more organized yet moderately sparse, with reduced long-range frontal-parietal coupling. At higher GAF ($u = 0.75$), connectivity is notably diminished and primarily confined to short-range fronto-central interactions, showing a transition toward sparser, more spatially localized connectivity. 
 Collectively, these results indicate that improved functional capacity (higher GAF) corresponds to decreased low-frequency connectivity, a pattern of reduced and more localized conditional dependence within these frequency bands. This inverse association between delta/theta connectivity and GAF is consistent with previous findings in first-episode schizophrenia, where excessive low-frequency synchronization has been linked to poor functional outcomes and cognitive deficits \citep{kam2013resting,andreou2015resting,di2015altered}.


\section{Discussion}

This article introduces a novel frequency-domain conditional graphical model for analyzing covariate-dependent multivariate time series. 
To the best of our knowledge, our model is the first approach that can capture conditional relationships across the entire time series while explicitly 
incorporating covariate information. We conclude this article by discussing some limitations and potential directions for future research. 
First, the proposed method assumes that the conditional spectral structure varies smoothly with a scalar covariate. 
This assumption may be inappropriate when the population contains heterogeneous subgroups, abrupt changes, or multidimensional covariate effects.
In such settings, subgroup-specific or mixture models may be more appropriate. Extending the method to multiple covariates is also nontrivial because direct multivariate kernel smoothing is subject to the curse of dimensionality. 
Additive models, single-index structures, or sufficient-dimension-reduction methods could provide more scalable extensions.
Second, in many applications, second-order frequency patterns may vary over time, resulting in nonstationary replicated high-dimensional time series. 
Possible extensions include incorporating the graphical models for nonstationary time series of \cite{basu2023graphical} and using estimators for high-dimensional time-varying spectral matrices proposed in \citet{li2021adaptive}. 
Third, the proposed method currently assumes that all time series are recorded at the same sampling rate. In practice, however, signals are often sampled at different frequencies. 
For example, researchers may wish to jointly analyze physiological signals such as heart rate variability, typically sampled around 1 Hz, together with EEG data. Future work will therefore focus on adapting the proposed method for time series with heterogeneous sampling rates. Lastly, to improve interpretability, one could impose sparsity constraints on the spectral precision matrices while simultaneously enforcing localization in frequency bands. A potential extension of the proposed estimation procedure would be to jointly incorporate localization and sparsity penalties, as demonstrated in \cite{namdari2024localized}.\\

\begin{center}

{\large\bf SUPPLEMENTARY MATERIAL}

\end{center}

\begin{description}
\item[Supplementary Materials:] PDF file including proofs of theoretical results.  (SuppCovHdSpec.pdf)
\item[R code:] R code containing code to generate simulated data and implement the proposed method. (code.zip)
\end{description}

\bibliographystyle{asa}
\bibliography{bibliography}
\end{document}